\documentclass[%
 reprint,
 amsmath,amssymb,
 aps, 
 prl, 
 superscriptaddress, 
]{revtex4-2}
\usepackage{makecell}
\usepackage{graphicx}
\usepackage{dcolumn}
\usepackage{physics}
\usepackage{xcolor}
\usepackage{float} 

\usepackage{array}
\usepackage{xcolor}
\usepackage{soul}
\usepackage{bm}
\usepackage{hyperref}
\usepackage{pdfpages}

\makeatletter
\AtBeginDocument{\let\LS@rot\@undefined}
\makeatother

\begin{document}

\preprint{APS/123-QED}

\title{Twist-Controlled Tunneling in Graphene Double Layers Reveals its Exciton-Condensate Goldstone Modes}

\author{Kenneth A. Lin}
\affiliation{
  Microelectronics Research Center, Department of Electrical and Computer Engineering, The University of Texas at Austin, Austin, TX 78758, USA
}

\author{Kenji Watanabe}
\affiliation{
  Research Center for Electronic and Optical Materials, National Institute of Materials Science, 1-1 Namiki, Tsukuba, 305-0044, Japan
}

\author{Takashi Taniguchi}
\affiliation{
  Research Center for Materials Nanoarchitectonics, National Institute of Materials Science, 1-1 Namiki, Tsukuba, 305-0044, Japan.
}

\author{Allan H. MacDonald}
\affiliation{
Department of Physics, The University of Texas at Austin, Austin, Texas 78712, USA
}

\author{Emanuel Tutuc}
\email[Corresponding Author: ]{etutuc@mail.utexas.edu}
\affiliation{
  Microelectronics Research Center, Department of Electrical and Computer Engineering, The University of Texas at Austin, Austin, TX 78758, USA
}

\date{\today}

\begin{abstract}
In the quantum Hall regime, electronic double layers host 
interlayer exciton condensate (XC) ground states when the Landau level 
filling is half-odd-integer per layer. 
Because XCs have a continuous broken symmetry, 
their low energy excitations are gapless Goldstone modes with linear dispersion. 
We study the tunneling current-voltage characteristics of graphene double layers in which
interlayer twists ($\theta$) are employed to impart tunable in-plane momenta during tunneling. 
As $\theta$ is increased, the Josephson-like zero-bias 
conductance peak observed at $\theta = 0^\circ$ is split in  
proportion to twist angle, revealing the XC Goldstone mode dispersion. 
\end{abstract}

\maketitle

When a continuous symmetry is spontaneously broken, gapless Goldstone modes dominate low energy excitation spectra. Notable examples include acoustic phonons, which follow from broken translation symmetry in crystals, and magnons, which follow from broken spin-rotational symmetry in ferromagnets \cite{TsujiHiggsGoldstoneCondensedMatter2024}. In closely spaced double layer systems, Coulomb interactions can stabilize exciton condensate (XC) states with spontaneous interlayer phase coherence. In particular, when a strong perpendicular magnetic field ($B$)
is present and each layer has a half-odd-integer Landau level (LL) filling (for example at total filling $\nu = \pm 1$ or $\pm 3$) electrons form an XC state that  
breaks the $U(1)$ symmetry associated with electron number 
conservation in each layer.  This broken symmetry state can be viewed 
as easy-plane anisotropic ferromagnetism of the pseudospins associated with the layer degree-of-freedom, or equivalently as an interlayer exciton condensate \cite{EisensteinExcitionCondensationReview2014}.  Clear evidence for XC states has been seen in GaAs/AlGaAs heterostructures and in graphene double layers.  Manifestations of interlayer phase coherence include
vanishing counterflow resistance and quantized Hall drag \cite{MindyKelloggVanishingHallGaAs2004, TutucCounterflowGaAs2004, KlitzingGaAsExciton2004, PerfectCoulombDragExciton2012, XiaomengQuantumHallDragExcitonGraphene2017, JIALiExcitonSuperfluidDoubleBilayerGraphene2017}.  One particularly interesting 
signal that has attracted considerable attention is the 
Josephson-like enhancement of tunneling conductance that appears at zero interlayer bias \cite{SpielmanResonantlyEnhancedDoubleLayerQuantumHallFerromagnet2000, KlitzingGaAsTunnelingExciton2009, DNandiTunnelingQuantumHallBilayerExciton2013, EmergenceOfInterlayerCoherenceInKenneth2022}.   

The Goldstone mode of quantum Hall bilayers results from kinetic coupling
between pseudospin phase \cite{FertigLinearGoldstoneMode1989, AllanKTDoubleLayerTheory1995} 
and layer polarization.  
Because layer polarization costs energy, the Goldstone mode in disorder-free systems disperses linearly with momentum \cite{FertigLinearGoldstoneMode1989, Zee1992}.
Weak interlayer tunneling couples to the XC order and 
can therefore be used as an attractive probe of condensate collective dynamics.
When the tunneling amplitude is position dependent, due for example to the addition of an in-plane component of the magnetic field ($B_\parallel $), interlayer tunneling current $(I_{\mathrm{Int}})$ vs voltage $(V_{\mathrm{Int}})$ 
characteristics probe finite momentum collective dynamics and can be used to study  the Goldstone mode dispersion \cite{BalentsTunnelingInPlaneDispersion2001, AdySternAllanMacdonaldTheoryInterlayerTunnelingBilayerQuantumHallFerromagnet2001, FoglerTunnelingInPlaneDispersion2001}. In this work, we study interlayer tunneling in graphene double layer devices in which a controlled twist between the graphene layers leads to an in-plane momentum shift during tunneling. We report the first observation of isolated conductance peaks associated with the system's Goldstone modes. In our devices, the Josephson-like zero-bias tunneling conductance peak is unambiguously split by an energy proportional to the twist-induced momentum, and is surprisingly insensitive to small changes in the layer filling factor. 

\begin{figure*}
\center\includegraphics[width=0.95\textwidth]{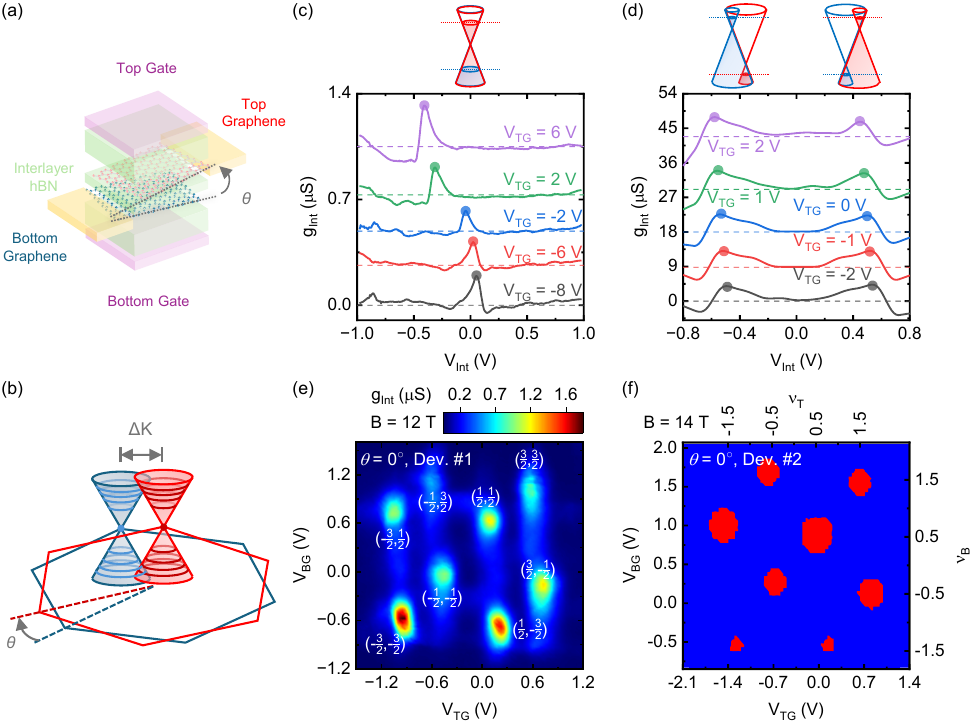}
\caption{
\label{fig:Fig1} 
(a) Device schematic. 
(b) In-plane momentum mismatch during tunneling due to a twist between the graphene layers. 
(c) $g_{\mathrm{Int}}$ vs $V_{\mathrm{Int}}$ for various $V_{\mathrm{TG}}$ at $B = 0$ T, $T = 1.5$ K, and $V_{\mathrm{BG}} =-5$ V in Device \#1 ($\theta = 0^\circ$). The schematic shows the band alignment corresponding to the single $g_{\mathrm{Int}}(V_{\mathrm{Int}})$ peak where the two layer's bands overlap. The dashed lines indicate the layer's Fermi levels. 
(d) $g_{\mathrm{Int}}$ vs $V_{\mathrm{Int}}$ for various $V_{\mathrm{TG}}$ at $B = 0$ T, $T = 1.5$ K, and $V_{\mathrm{BG}} =0$ V in Device \#3 ($\theta = 1.0^\circ$). The schematic shows the band alignments at the two $g_{\mathrm{Int}}(V_{\mathrm{Int}})$ peaks, where the bands intersect along lines. 
(e) $g_{\mathrm{Int}}$ vs $V_{\mathrm{TG}}$ and $V_{\mathrm{BG}}$ in the limit of $V_{\mathrm{Int}} = 0$ V in the $N = 0$ LL, for Device \#1 ($\theta = 0^\circ$). Tunneling conductance peaks are visible at half-odd integer layer fillings for total fillings of $\nu = \pm1$ and $\pm3$. Adapted from Ref. \cite{EmergenceOfInterlayerCoherenceInKenneth2022}. 
(f) Binary map marking the presence of Josephson-like, zero-bias tunneling conductance peaks (red) in the $N=0$ LL sector for Device \#2 ($\theta = 0^\circ$). 
}
\end{figure*}

Prior tilted-field experiments \cite{SpielmanLinearlyDispersingCollectiveMode2001} 
performed in GaAs/AlGaAs heterostructures show a reduction in the zero-bias tunneling conductance peak height in response to an applied $B_\parallel $, but not the splitting predicted by theory \cite{BalentsTunnelingInPlaneDispersion2001, AdySternAllanMacdonaldTheoryInterlayerTunnelingBilayerQuantumHallFerromagnet2001, FoglerTunnelingInPlaneDispersion2001}, complicating their interpretation.  In those studies the Goldstone mode dispersion was inferred from the evolution of a subtle feature in $I_{\mathrm{Int}}(V_{\mathrm{Int}})$ visible only in $d^2I_{\mathrm{Int}}/dV_{\mathrm{Int}}^2$. Because they have larger interaction energy scales, graphene double layers [Fig. \ref{fig:Fig1}(a)] provide an attractive platform to clarify the nature of tunneling in interlayer XCs, however their 1--2 nm layer separation ($d$) limits the momentum shift $\Delta K = e B_\parallel d/\hbar$ that can be achieved by an applied $B_\parallel $.  We overcome this restriction by instead introducing a small twist ($\theta$) between the graphene layer crystal axes [Fig. \ref{fig:Fig1}(b)], which adds a momentum shift $\Delta K = \hat{z} \times \theta \mathbf{K}$ in tunneling \cite{RafiMoireBands2011,ManchesterTwistControlled2014}. We use multiple double monolayer graphene tunneling devices with different interlayer twist angles, each consisting of independently contacted monolayer graphene electrodes separated by a thin hexagonal boron-nitride (hBN) tunnel barrier and fabricated using a layer-by-layer dry transfer process. The graphene electrodes originate from the same mechanically exfoliated flake to ensure exquisite interlayer twist control \cite{KyoungHighRotationalAccuracy2016} throughout the transfer process. The graphene double layer devices are encapsulated with hBN dielectrics \cite{hBNSubstrates2010}, and multiple edge contacts \cite{OneDimensionalEdgeContact2013} to each layer enable four-point tunneling current and voltage measurement. Top ($V_{\mathrm{TG}}$) and bottom ($V_{\mathrm{BG}}$) gates independently control the layer densities. In each device, the twist angle is set during fabrication and directly controls the magnitude of the momentum shift. Table \ref{tab:Tab1} lists the key parameters of the tunneling devices studied, including interlayer tunneling amplitudes ($t$) and capacitances ($C_{\mathrm{Int}}$) measured at $B=0$ T, and device tunneling areas $A$.
We note that Devices \#1 and \#3 have been studied in previous work \cite{EmergenceOfInterlayerCoherenceInKenneth2022, KennethTunnelingEnergyhBNBarrier2025, InteractionDrivenChargeTransferKenneth2026}.

\begin{table}
\caption{\label{tab:Tab1} Key parameters of tunneling devices studied.}
\centering
\begin{ruledtabular}
\begin{tabular}{cccccc}
\# & $\theta$ & \shortstack{hBN Barrier\\Thickness}
   & \shortstack{$C_{\mathrm{Int}}$\\($\mu$F/cm$^2$)}
   & $t$ ($\mu$eV) & A ($\mu$m$^2$) \\
1 & $0^\circ$   & 5L & 1.5  & 1   & 50 \\ 
2 & $0^\circ$   & 4L & 1.6  & 8.9 & 19 \\ 
3 & $1.0^\circ$ & 4L & 1.7  & 7   & 40 \\ 
4 & $1.5^\circ$ & 5L & 1.45 & 0.5 & 50 \\ 
5 & $2.2^\circ$ & 4L & 1.55 & 8   & 2  \\ 
\end{tabular}
\end{ruledtabular}
\end{table}

We determine the interlayer twist angle in each graphene double layer device by examining the tunneling conductance $g_{\mathrm{Int}} = dI_{\mathrm{Int}}/dV_{\mathrm{Int}}$ vs $V_{\mathrm{Int}}$ at $B = 0$ T. Here $I_{\mathrm{Int}}$ is measured by applying a voltage to the top layer while holding the bottom layer at ground. Separate voltage probes are used to measure the four-point $V_{\mathrm{Int}}$, removing contributions from contact resistances. Because $I_{\mathrm{Int}}$ is small, the graphene electrodes can be treated as equipotential layers. Energy and momentum conserving resonant tunneling distinguishes devices with zero and finite twist angles. Figure \ref{fig:Fig1}(c) shows $g_{\mathrm{Int}}$ vs $V_{\mathrm{Int}}$ in Device \#1, whose layers are aligned, measured 
for various $V_{\mathrm{TG}}$ at $B = 0$ T, $T = 1.5$ K, and $V_{\mathrm{BG}} = -5$ V. A 
single prominent peak in $g_{\mathrm{Int}}$ that evolves with the $V_{\mathrm{TG}}$ marks the resonance condition when the energy bands of the two layers overlap, a condition that is unique to resonant tunneling in graphene double layers with zero twist. Figure \ref{fig:Fig1}(d) shows $g_{\mathrm{Int}}$ vs $V_{\mathrm{Int}}$ and $V_{\mathrm{TG}}$ at $B = 0$ T, $T = 1.5$ K, and $V_{\mathrm{BG}} = 0$ V in Device \#3 ($\theta = 1.0^\circ$). 
The finite $\theta$ induces a relative momentum 
shift $\Delta K$ between the two layers $\mathbf{K}$ valleys, leading to two distinct biasing conditions where the layers energy bands intersect along a line, marked by two prominent peaks in $g_{\mathrm{Int}}$ vs $V_{\mathrm{Int}}$. 
The twist angle of each device studied was determined by using a single particle tunneling model and calculating best fits to the experimental data [see Fig. S1 of Supplemental Material]. 

In graphene double layers, interlayer phase coherence develops in the quantum Hall regime when each layer is in the lowest orbital $N=0$  LL, at total LL filling factor $\nu = \pm 1$ and $\pm 3$ \cite{XiaomengQuantumHallDragExcitonGraphene2017, JIALiExcitonSuperfluidDoubleBilayerGraphene2017, EmergenceOfInterlayerCoherenceInKenneth2022}.  The interlayer phase coherence has been
revealed by Josephson-like tunneling  and other transport anomalies at zero interlayer bias in twist aligned ($\theta = 0^\circ$) graphene double layers. Figure \ref{fig:Fig1}(e) shows $g_{\mathrm{Int}}$ in the limit of $V_{\mathrm{Int}} = 0$ V vs $V_{\mathrm{TG}}$ and $V_{\mathrm{BG}}$ for Device \#1 ($\theta = 0^\circ$) at $B = 12$ T and $T = 1.5$ K. Clear $g_{\mathrm{Int}}$ peaks appear when the top (bottom) layer filling factor $\nu_{\mathrm{T}}$ ($\nu_{\mathrm{B}}$) are at half integers such that the total filling factor is $\nu = \nu_{\mathrm{T}} + \nu_{\mathrm{B}} = \pm1$ or $\pm 3$, with difference $\nu_{\mathrm{T}} - \nu_{\mathrm{B}} = 0$ or $\pm2$. At each of these $\nu = \pm 1$ and $\pm 3$ states we observe a sharp Josephson-like zero-bias tunneling conductance enhancement with a linewidth significantly narrower than the $B=0$ T tunneling resonances \cite{EmergenceOfInterlayerCoherenceInKenneth2022}. The Josephson-like zero-bias tunneling peaks are stable against layer filling factor variations \cite{EmergenceOfInterlayerCoherenceInKenneth2022}, consistent with the theoretical description of tunneling in the presence of spontaneous interlayer phase coherence. This experimental observation also rules out band tunneling effects. 
Figure \ref{fig:Fig1}(f) shows a binary map that marks the presence of the zero-bias peak (red) in the $N=0$ sector for a separate device (Device \#2, $\theta = 0^\circ$) at $B = 14$ T and $T = 1.5$ K. The zero-bias peaks persist up to a detuning of $\Delta\nu_{\mathrm{T}} = \Delta\nu_{\mathrm{B}} = 0.3$ around the eight $\nu = \pm 1$ and $\pm 3$ points. Interlayer tunneling near zero interlayer bias is therefore an effective probe of interlayer phase coherence and the XC in graphene double layers at $\nu = \pm 1$ and $\pm 3$.

\begin{figure}
\center\includegraphics[width=0.4825\textwidth]{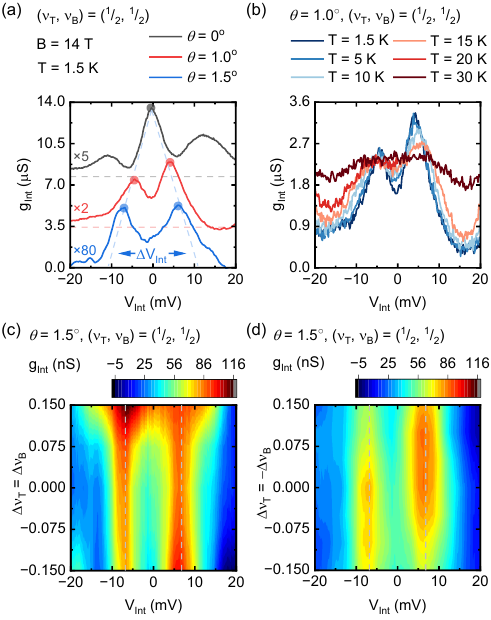}
\caption{
\label{fig:Fig2} 
(a) $g_{\mathrm{Int}}$ vs $V_{\mathrm{Int}}$ at $B = 14$ T, $T = 1.5$ K, and $(\nu_\mathrm{T}, \nu_\mathrm{B}) = (1/2, 1/2)$ for devices with different interlayer twist angles. The traces are scaled to account for differences in magnitude. The zero-bias tunneling conductance peak visible at $\theta=0^\circ$ device is suppressed and split into two symmetric resonances at finite $\theta$. 
(b) $g_{\mathrm{Int}}$ vs $V_{\mathrm{Int}}$ at different temperatures measured at $(\nu_\mathrm{T}, \nu_\mathrm{B}) = (1/2, 1/2)$ and $\theta=1.0^\circ$. 
(c)--(d) $g_{\mathrm{Int}}$ vs $V_{\mathrm{Int}}$ near $(\nu_\mathrm{T}, \nu_\mathrm{B}) = (1/2, 1/2)$ for the $\theta=1.5^\circ$ device with layer detuning (c) $\Delta \nu_{\mathrm{T}} = \Delta \nu_{\mathrm{B}}$ and (d) $\Delta \nu_{\mathrm{T}} = -\Delta \nu_{\mathrm{B}}$. The position of the split resonance is insensitive to variations in the layers filling factors. 
}
\end{figure}

We now turn to the effect of twist angle and the associated in-plane momentum on the zero-bias tunneling anomalies in graphene double layers. For each device the gates are biased such that $(\nu_{\mathrm{T}}, \nu_{\mathrm{B}}) = ({1}/{2}, {1}/{2})$. 
Figure \ref{fig:Fig2}(a) shows the tunneling characteristics at small interlayer biases for devices with $\theta = 0^\circ$ (Device \#1), $\theta = 1.0^\circ$ (Device \#3), and $\theta = 1.5^\circ$ (Device \#4) at $B = 14$ T and $T = 1.5$ K. The $g_{\mathrm{Int}}$ vs $V_{\mathrm{Int}}$ traces have been scaled vertically to account for differences in tunneling magnitude arising from variations in barrier thickness and active area. The $\theta = 0^\circ$ data shows the zero-bias $g_{\mathrm{Int}}$ peak associated with interlayer coherence. We note, however, that unlike Josephson junctions the strongly enhanced zero-bias tunneling conductance observed for the XC in quantum Hall bilayers remains finite in magnitude, and is not accompanied by a zero-bias supercurrent 
expected theoretically \cite{Zee1992,SuCriticalPseudospinTransferTorqueTheory2010,SodemannTheoryTransportPhenomenaInCoherenceQHBilayers2014}. 
In addition, previous work \cite{SpielmanResonantlyEnhancedDoubleLayerQuantumHallFerromagnet2000, KlitzingGaAsTunnelingExciton2009, DNandiTunnelingQuantumHallBilayerExciton2013, EmergenceOfInterlayerCoherenceInKenneth2022} has shown that the maximum tunneling current is orders of magnitude smaller than the value expected in disorder-free systems. Indeed, the product of the maximum conductance 
and the zero-bias peak width observed here ($\sim 5 \mathrm{nA}$) is approximately four orders of 
magnitude smaller than the value of the zero-bias critical current
$I_{\max}^{\infty}=etnA/\hbar$ ($\sim 40 \mathrm{\mu A}$) expected in the limit of no-disorder and 
infinite XC phase stiffness \cite{SuCriticalPseudospinTransferTorqueTheory2010}; 
here $n = \nu eB/h$ is the total density. This longstanding discrepancy is usually ascribed to the presence of randomly distributed charged vortices (merons) in the system induced by potential disorder \cite{BalentsTunnelingInPlaneDispersion2001,FoglerTunnelingInPlaneDispersion2001,Eastham2009Vortex,TimoHyart2011}. 

The data for $\theta > 0^\circ$ in Fig. \ref{fig:Fig2}(a) show a clear symmetric splitting of the zero-bias $g_\mathrm{Int}$ peak, which increases with $\theta$, as expected theoretically
\cite{BalentsTunnelingInPlaneDispersion2001, AdySternAllanMacdonaldTheoryInterlayerTunnelingBilayerQuantumHallFerromagnet2001, FoglerTunnelingInPlaneDispersion2001}, and is the fingerprint of the Goldstone mode of the broken symmetry state at half-filled LLs. The $V_{\mathrm{Int}}$ values at which peaks occur 
explicitly measures the collective mode energies of the XC state at 
the twist-induced wavevector $q = \Delta K$.  According to theory \cite{AdySternAllanMacdonaldTheoryInterlayerTunnelingBilayerQuantumHallFerromagnet2001, TimoHyart2011},
the peaks are broadened both by the finite correlation length of the 
exciton phase when $t=0$ and by the finite lifetimes of the collective modes.
Because the twist-induced in-plane momenta in our experiments are more than an order of magnitude larger than the values achieved using an in-plane magnetic field in GaAs/AlGaAs heterostructures, the observed signatures are qualitatively stronger than in prior experiments \cite{SpielmanLinearlyDispersingCollectiveMode2001}. 

In Fig. \ref{fig:Fig2}(b), we plot $g_{\mathrm{Int}}$ vs $V_{\mathrm{Int}}$ at a series of 
temperatures from $T =1.5$ K to $30$ K at $B = 14$ T for $\theta = 1.0^\circ$ (Device \#3).
The $\theta$-dependent split resonances are 
clearly visible up to $T \sim 20$ K, mirroring the temperature dependence of the Josephson-like zero-bias peaks observed in devices with $\theta = 0^\circ$ \cite{EmergenceOfInterlayerCoherenceInKenneth2022}. Figure \ref{fig:Fig2}(c) further shows $g_{\mathrm{Int}}$ vs $V_{\mathrm{Int}}$ when the layer’s filling factors are varied concomitantly between $\Delta \nu_{\mathrm{T}} = \Delta \nu_{\mathrm{B}} = -0.15$ to $0.15$ at $B = 14$ T and $T = 1.5$ K for the $\theta = 1.5^\circ$ device. Figure \ref{fig:Fig2}(d) shows a similar dataset measured when the layer's filling factors are oppositely varied from $\Delta \nu_{\mathrm{T}} = -\Delta \nu_{\mathrm{B}} = -0.15$ to $0.15$. As the top and bottom layer filling factors are detuned, the position of the split peak in $V_{\mathrm{Int}}$ (dashed lines) remains stable against variations in layer filling factor. The stability of the peak splitting excludes single particle tunneling as the origin of the effect \footnote{In a non-interacting picture, tunneling conductance is proportional to an integral of the layer's density of states product evaluated at $E$ in one layer and $E + e V_{\mathrm{Int}}$ in the other, which cannot be maximized at fixed $V_{\mathrm{Int}}$ over finite ranges of layer filling factors. Rather, the Fig. \ref{fig:Fig2}(c)--(d) data suggests tunneling indeed probes the dispersion of the underlying collective mode.}. These observations demonstrate that interlayer coherence survives over a substantial range of layer polarization and filling factor around $(\nu_{\mathrm{T}}, \nu_{\mathrm{B}}) = ({1}/{2}, {1}/{2})$. Indeed, at finite twist angles tunneling is generally enhanced by changes in total filling factor. 
Changes in local filling factor -- due to either disorder or gate voltage changes -- are accommodated by introducing charged vortices \cite{AllanKTDoubleLayerTheory1995} into the layer pseudospin field. 
These charged vortices are expected to form a honeycomb lattice in absence of disorder \cite{ZouVortexLattice2025}, as confirmed by a recent study \cite{LeeVortexEvidence2026}. 
At finite twist, tunneling is generally enhanced when the total filling factor changes because the density of vortices increases, decreasing the length scale on which the interlayer phase changes, and increasing the coupling to finite-momentum interlayer tunneling. The presence of vortices is almost certainly responsible for the orders of magnitude decrease in the tunneling current compared to ${I}_{max}^{\infty}$.  

\begin{figure}
\center\includegraphics[width=0.4825\textwidth]{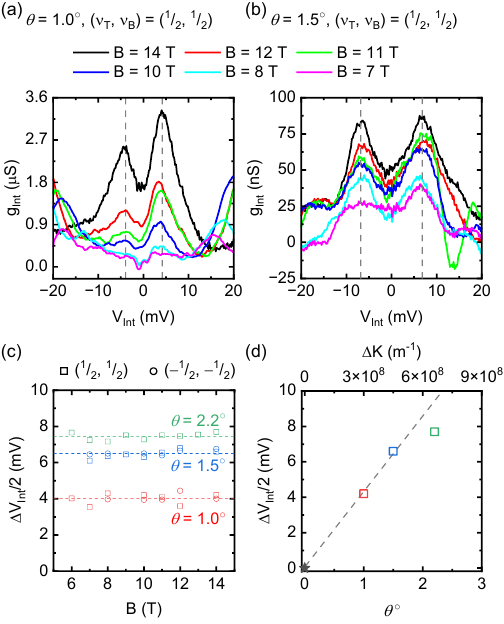}
\caption{
\label{fig:Fig3} 
(a)--(b) $B$-dependence of $g_{\mathrm{Int}}$ vs $V_{\mathrm{Int}}$ for the (a) $\theta = 1.0^\circ$ device and (b) $\theta = 1.5^\circ$ device at $(\nu_\mathrm{T}, \nu_\mathrm{B}) = (1/2, 1/2)$. 
(c) Peak splitting magnitude $\Delta V_{\mathrm{Int}}/2$ vs $B$. 
(d) $\Delta V_{\mathrm{Int}}/2$  vs $\theta$ (bottom axis) and the corresponding $\Delta K$ (top axis), at $(\nu_\mathrm{T}, \nu_\mathrm{B}) = (1/2, 1/2)$ and $B = 14$ T. 
}
\end{figure}

Figure \ref{fig:Fig3}(a) shows $g_{\mathrm{Int}}$ vs $V_{\mathrm{Int}}$ at magnetic fields ranging from $B=7$ T to $14$ T and $T = 1.5$ K for the $\theta = 1.0^\circ$ device. Figure \ref{fig:Fig3}(b) shows a similar dataset for the $\theta = 1.5^\circ$ device at the same temperature and magnetic fields. In both cases the $g_{\mathrm{Int}}(V_{\mathrm{Int}})$
peak positions (dashed lines) remain relatively insensitive to changes in $B$. The  measured splitting magnitudes ($\Delta V_{\mathrm{Int}}/2$) are plotted vs $B$ at $\nu = \pm1$ in Fig. \ref{fig:Fig3}(c) for different $\theta$. The data show that the splitting increases with $\theta$, and is relatively insensitive to $B$, indicating the peak splitting is largely controlled by the in-plane momentum shift during tunneling. In Fig. \ref{fig:Fig3}(d), we plot $\Delta V_{\mathrm{Int}}/2$ vs $\theta$ at $B = 14$ T and $(\nu_{\mathrm{T}}, \nu_{\mathrm{B}}) = ({1}/{2}, {1}/{2})$. The top axis denotes the equivalent in-plane momentum shift $\Delta K = \hat{z} \times \theta \mathbf{K}$. A linear fit of $e\Delta V_{\mathrm{Int}}/2$ vs $\hbar u \Delta K$ at low momenta (dashed line) yields the Goldstone mode velocity $u=2.2 \times 10^4$ m/s. 

The phase space of double layers is controlled by the dimensionless parameter $d/\ell_B$, where $\ell_B = \sqrt{\hbar/eB}$ is the magnetic length. The $d/\ell_B=0$ and $d/\ell_B=\infty$ are the strongly and weakly interacting limits, respectively. Experimentally, states with interlayer coherence are observed at $d/\ell_B \lessapprox 1.8$. For the range of magnetic fields studied here, $B = 7$ to $14$ T, $d/\ell_B$ varies between 0.15 to 0.29. In this $d/\ell_B$ range the Goldstone mode velocity is $u=2.2\times10^4$ m/s, without a discernible dependence on $d/\ell_B$. By comparison, measurements in GaAs/AlGaAs double layers at $(\nu_{\mathrm{T}}, \nu_{\mathrm{B}}) = ({1}/{2}, {1}/{2})$ \cite{SpielmanLinearlyDispersingCollectiveMode2001} found a velocity $u=1.4\times10^4$ m/s in the $d/\ell_B$ range of 1.61--1.76, also without a discernible dependence on $d/\ell_B$. Based on these observations we conclude that the Goldstone mode velocity has a generally weak dependence on $d/\ell_B$, a plausible finding as we discuss below. 

When the layer degree-of-freedom is mapped to a pseudospin, interlayer coherent states are easy-plane quantum Hall ferromagnets. The Goldstone mode velocity is related to the in-plane pseudospin stiffness ($\rho$) and an exchange-enhanced interlayer capacitance ($\Gamma$) by $u = ({e}/{\hbar}) \sqrt{ {\rho}/{\Gamma} }$ \cite{AllanKTDoubleLayerTheory1995, AdySternAllanMacdonaldTheoryInterlayerTunnelingBilayerQuantumHallFerromagnet2001, TimoHyart2011}. The pseudospin stiffness, which characterizes the energy cost of in-plane pseudospin gradients, decreases with $d/\ell_B$ \cite{AllanKTDoubleLayerTheory1995}. In contrast, the quantity $\Gamma^{-1}$, which gauges the energy cost of layer charge imbalance, grows with $d/\ell_B$. It is therefore plausible that these two trends conspire to yield a Goldstone mode velocity relatively insensitive to $d/\ell_B$. In the $d/\ell_B$ range studied here, theoretical estimates place the Goldstone mode velocity at approximately $3\times10^4$ m/s, in reasonable agreement with experiment, with a capacitive enhancement of $10$ and a pseudospin stiffness of $0.5$ meV \cite{AllanKTDoubleLayerTheory1995}. 

To conclude, we show that twist-controlled interlayer tunneling in graphene double layers reveals anomalies at small interlayer voltages. The interlayer twist angle controls the in-plane momentum mismatch during tunneling and in this way suppresses the Josephson-like zero-bias conductance peak associated with interlayer phase coherence, which splits into two side peaks as a function of interlayer voltage. The resonances splitting reveals the energy-momentum dispersion of the XC Goldstone mode, and the experimentally 
extracted values for the mode velocity are in reasonable agreement with theoretical 
predictions. While our observations represent important progress in understanding these collective transport anomalies, mysteries remain.
The measured tunneling conductance values are orders of magnitude smaller than naively expected, most likely due to the presence of charged vortices induced by disorder and gate voltages, and the expected 
dissipationless zero-bias current is not observed. It will be interesting to see if that landmark can be achieved by devising methods to pin the vortices, such as by aligning graphene and hBN layers to create a moir\'e pinning landscape. 

\begin{acknowledgments}
\textit{Acknowledgments--}The work at The University of Texas at Austin was supported by the Army Research Office under Grant W911NF-22-1-0160, Lyda Hill Philanthropies, the National Science Foundation (NSF) Grants MRSEC DMR-2308817 and ECCS-2122476, and the Welch Foundation Grant F-2169-20230405.
K.W. and T.T. acknowledge support from the JSPS KAKENHI (Grants 21H05233 and 23H02052), the CREST (JPMJCR24A5), and JST and World Premier International Research Center Initiative (WPI), MEXT, Japan.

\textit{Data availability--}The data that support the findings are available from the corresponding author upon reasonable request.
\end{acknowledgments}


\bibliographystyle{apsrev4-2}
\bibliography{biblio.bib}

\clearpage


\section*{Supplementary material}

# Supplemental Material for Twist-Controlled Tunneling in Graphene Double Layers Reveals its Exciton-Condensate Goldstone Modes


Kenneth A. Lin,[1] Kenji Watanabe,[2] Takashi Taniguchi,[3] Allan H. MacDonald,[4] and Emanuel Tutuc[1,*]

[1]*Microelectronics Research Center, Department of Electrical and Computer Engineering, The University of Texas at Austin, Austin, TX 78758, USA*

[2]*Research Center for Electronic and Optical Materials, National Institute of Materials Science, 1-1 Namiki, Tsukuba, 305-0044, Japan*

[3]*Research Center for Materials Nanoarchitectonics, National Institute of Materials Science, 1-1 Namiki, Tsukuba, 305-0044, Japan.*

[4]*Department of Physics, The University of Texas at Austin, Austin, Texas 78712, USA*

## TWIST ANGLE DETERMINATION

The twist angle ($\theta$) between the graphene electrodes for each tunneling device studied in the main text is set during fabrication. For devices with nonzero twist ($\theta > 0^\circ$), we confirm $\theta$ by examining resonant tunneling characteristics at zero magnetic field. A twist between the two layers' crystal axes induces a relative shift $\Delta\mathbf{K} = \hat{z} \times \theta\mathbf{K}$ between the band minima at each layer's $\mathbf{K}$ point, and a corresponding momentum mismatch $\hbar\Delta\mathbf{K}$ during tunneling which leads to resonances whose feature positions depend on the twist angle [1, 2]. To determine the twist angle, we employ a single particle perturbative tunneling model [3–8]. The band alignment of the top (bottom) electrode is described by an electrostatic potential $\phi_{\mathrm{T}}$ ($\phi_{\mathrm{B}}$) relative to ground,

$$C_{\mathrm{Int}}\Big(\phi_{\mathrm{T}} - \phi_{\mathrm{B}}\Big) - C_{\mathrm{TG}}\Big(V_{\mathrm{TG}} - \phi_{\mathrm{T}}\Big) = Q_{\mathrm{T}}\Big(\mu_{\mathrm{T}}, \phi_{\mathrm{T}}\Big) \tag{1}$$

$$C_{\mathrm{Int}}\Big(-\phi_{\mathrm{T}} + \phi_{\mathrm{B}}\Big) - C_{\mathrm{BG}}\Big(V_{\mathrm{BG}} - \phi_{\mathrm{B}}\Big) = Q_{\mathrm{B}}\Big(\mu_{\mathrm{B}}, \phi_{\mathrm{B}}\Big) \tag{2}$$

where $\mu_{\mathrm{T}}$ ($\mu_{\mathrm{B}}$) is the top (bottom) layer chemical potential, $Q_{\mathrm{T}}$ ($Q_{\mathrm{B}}$) the charge per unit area on the top (bottom) electrodes, $C_{\mathrm{TG}}$ ($C_{\mathrm{BG}}$) the top (bottom) gate capacitance, and $C_{\mathrm{Int}}$ the interlayer capacitance. The tunneling current is,

$$I_{\mathrm{Int}} = -e \int_{-\infty}^{\infty} T(E) \left[ f(E - \mu_T) - f(E - \mu_B) \right] dE \tag{3}$$

where $E$ is the energy and $f(E)$ is the Fermi-Dirac distribution. The tunneling rate $T(E)$ is given by

$$T(E) = \frac{2\pi}{\hbar} \sum_{\mathbf{k}_{\mathrm{T}}, \mathbf{k}_{\mathrm{B}}; s, s'} |t|^2 A_{\mathrm{T}}(\mathbf{k}_{\mathrm{T}}, E) A_{\mathrm{B}}(\mathbf{k}_{\mathrm{B}}, E) \, \delta_{\mathbf{k}_{\mathrm{T}}, \mathbf{k}_{\mathrm{B}} + \Delta\mathbf{K}} \tag{4}$$

where $t$ is the interlayer coupling, $\mathbf{k}_{\mathrm{T}}$ ($\mathbf{k}_{\mathrm{B}}$) is the top (bottom) layer momentum, $\Delta\mathbf{K} = \mathbf{k}_{\mathrm{T}} - \mathbf{k}_{\mathrm{B}}$ the momentum mismatch, $A_{\mathrm{T,B}}(\mathbf{k}_{\mathrm{T,B}}, E)$ the Lorentzian spectral density of the top and bottom layers,

$$A_{\mathrm{T,B}}(\mathbf{k}_{\mathrm{T,B}}, E) = \frac{1}{\pi} \frac{\Gamma}{\left(E - \epsilon_{\mathrm{T,B}}(\mathbf{k}_{\mathrm{T,B}})\right)^2 + \Gamma^2} \tag{5}$$

and $\epsilon_{\mathrm{T,B}}(\mathbf{k}) = -e\phi_{\mathrm{T,B}} + \epsilon(\mathbf{k}_{\mathrm{T,B}})$ are the top and bottom layers energy-momentum dispersion, and $\Gamma$ is the quasiparticle state energy broadening.


* Corresponding Author: etutuc@mail.utexas.edu

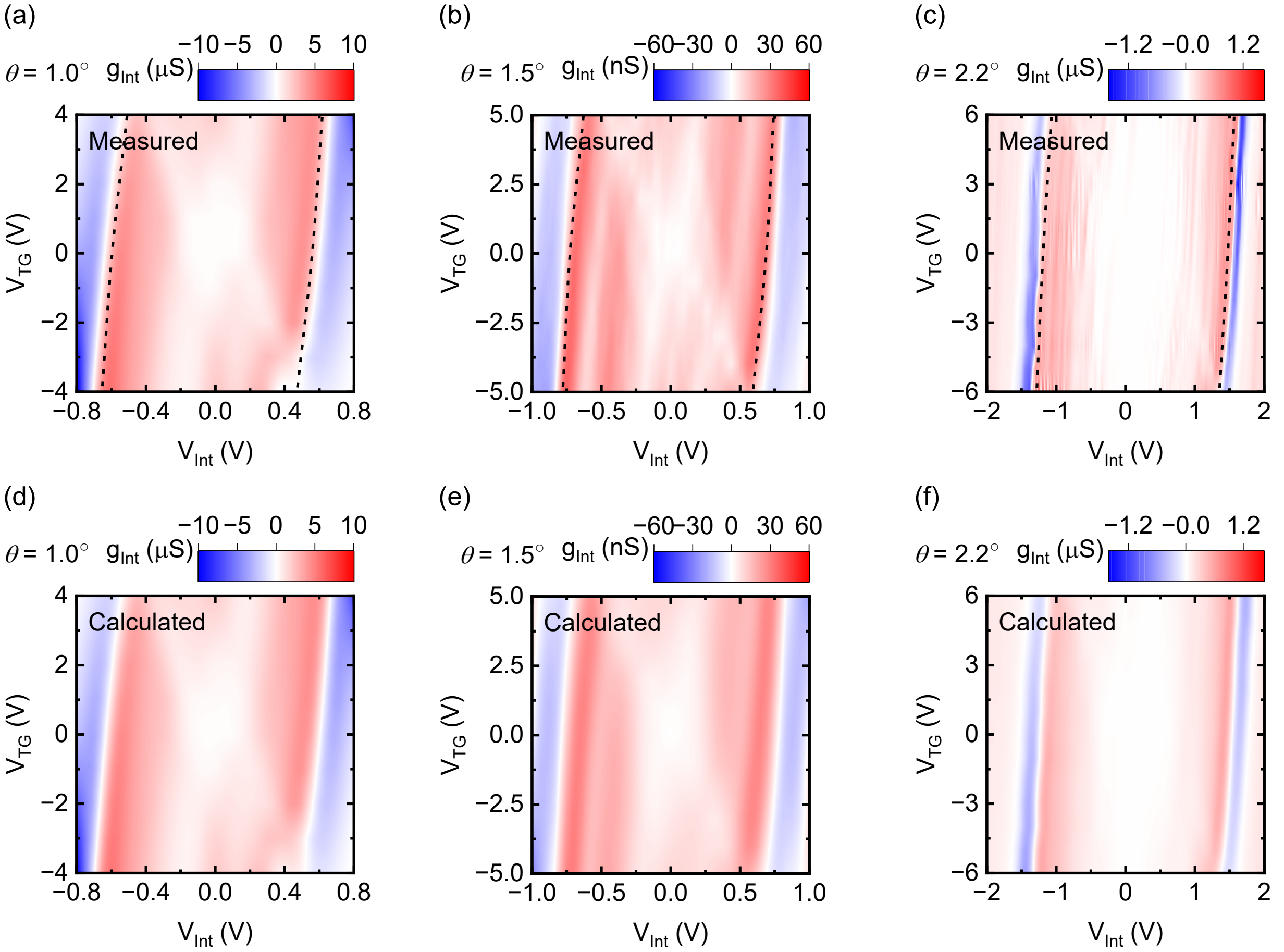



FIG. S1. (a)–(c) $g_{\mathrm{Int}}$ vs $V_{\mathrm{Int}}$ and $V_{\mathrm{TG}}$ at $B = 0$ T, $V_{\mathrm{BG}} = 0$ V, and $T = 1.5$ K, for devices #3–#5 whose twists are $\theta = 1.0^\circ$, $1.5^\circ$, and $2.2^\circ$ respectively. (d)–(f) Calculated $g_{\mathrm{Int}}$ for the same biasing conditions that best fit the measured data.

Figure S1(a)–(c) show $g_{\mathrm{Int}} = dI_{\mathrm{Int}}/dV_{\mathrm{Int}}$ as a function of $V_{\mathrm{Int}}$ and $V_{\mathrm{TG}}$ measured at $B = 0$ T, $V_{\mathrm{BG}} = 0$ V, and $T = 1.5$ K, for devices #3–#5 whose twists are $\theta = 1.0^\circ$, $1.5^\circ$, and $2.2^\circ$ respectively. Two peaks in the $g_{\mathrm{Int}}$ data (dashed lines) evolve with $V_{\mathrm{Int}}$ and $V_{\mathrm{TG}}$, and mark the symmetric resonance conditions where the two layer's displaced Dirac cones intersect along a line, a signature of momentum conserving tunneling in the presence of a small interlayer twist angle. Furthermore, the resonances occur at larger $V_{\mathrm{Int}}$ as the twist angle increases, reflecting a larger energy difference between the two layer's Dirac cones required to compensate the twist-induced momentum mismatch. Figure S1(d)–(f) shows calculations for the same biasing conditions to best fit the measured data. We find that the quasiparticle state broadening $\Gamma = 19$ meV, 25 meV, and 25 meV, and the interlayer hopping energy $t = 6.9$ $\mu$eV, 0.5 $\mu$eV, and 7.5 $\mu$eV best fit the $\theta = 1.0^\circ$, $1.5^\circ$, and $2.2^\circ$ data respectively. The excellent agreement between the measured and calculated resonant tunneling characteristics at $B = 0$ T confirms the interlayer twist angles between each device's graphene electrodes.

---



\end{document}